\pdfoutput=1
\documentclass[sigconf,nonacm]{acmart}
\AtBeginDocument{%
  }

\usepackage{tikz}
\usepackage{enumitem}

\usepackage{cleveref}
\usepackage{subfig}
\begin{document}

\title{100\% Upcycling of PlayStation 4: A Feasibility Study}

\author{Christian Hakert}
\affiliation{%
  \institution{RWTH Aachen University}
  \country{Germany}}

\author{Jen-Hung Wang}
\affiliation{%
  \institution{KTH Royal Institute of Technology}
  \country{Sweden}}

\author{Jian-Jia Chen}
\affiliation{%
  \institution{RWTH Aachen University}
  \country{Germany}}

\author{En-Te Hwu}
\affiliation{%
  \institution{Technical University of Denmark}
  \department{Department of Health Technology}
  \country{Denmark}}

\renewcommand{\shortauthors}{Hakert et al.}

\begin{abstract}
Outdated gaming consoles, such as the PlayStation 4 (PS4), frequently become obsolete due to lack of compatibility with modern games, even though the hardware is still entirely intact. We envision a 100\% upcycling of used PS4 consoles into an atomic force microscope (AFM). This includes remodeling the optical drive to a nanoscale imaging element and hosting image analysis software on the PS4.
In this work, we show the feasibility of this upcycling initiative by explaining the remodeling of the optical drive and focus on the deployment of image analysis software to the PS4. A comparison to a modern computer system shows that the PS4 can operate for at least several thousand hours without reaching a break-even point in CO2 emissions compared to a modern computer system.
\end{abstract}



\maketitle

\section{Introduction -- The Vision of 100\% PS4 Upcycling}

Upon the release of new hardware generations, old hardware can become obsolete in large amounts within an extremely short time period, although the hardware is still functionally capable. In case of gaming consoles, this effect is even more extreme due to the pressure of incompatibility of games with older generation gaming consoles. With the release of PlayStation 5, PlayStation 4 (PS4) became the outdated obsolete hardware model and is available as unused obsolete hardware in many places. To avoid trashing this unused hardware, upcycling the device to fulfill another functionality is an option.
In order to upcycle these functionally intact obsolete hardware components, we envision the repurposing of PlayStation 4 gaming consoles to atomic force microscopes (AFM).
For this, we repurpose the laser of the optical drive as a nanoscale imaging element. The mechanical components of the optical drive, including the spindle motor, are used to position the imaging element over the sample. The basis for this is already part of published research in the past.
Beyond that, we envision a 100\% upcycling of PS4 hardware units, which implies that all available components are used for the construction of the AFM. The central components to be used for the upcycling are identified as the optical drive and the compute platform, including CPU, GPU, Memory and IO. While the optical drive is converted into the nanoscale imaging element and mechanical positioning unit, the compute platform is used to execute control algorithms of the nanoscale imager and to conduct image post-processing. \emph{This paper focuses specifically on the compute platform of the PS4 and how it can be used to host the required software}.

While this paper conducts a specific investigation of the compute platform of the PS4, the entire upcycling to an AFM forms a large future initiative beyond the scope of this paper. While the upcycled AFM makes a product on its own, this initiative focuses on the process of upcycling and the methodologies as a product. This forms so called upcycling kits, which contain all the material and directions to upcycle a PlayStation 4 to an AFM. These upcycling kits are envisioned to be disseminated into schools and curricular activities in order to support education about upcycling of fully functional outdated hardware in a wide society.

While this vision forms a large future initiative, lasting for upcoming years, this paper studies the technical feasibility of the upcycling methodologies for a PlayStation 4 into an AFM with a specific focus on the compute platform and lays out fundamental basics to assess the potential impact of upcycling. We show how the compute platform of the PlayStation 4 can be used to host the control software for the AFM. We further analyze the impact on the CO2 emission when using the PS4 as a computer platform, instead of choosing a normal PC.

In this paper, we make the following contributions:
\begin{itemize}%
  \item upcycling of the PS4 compute platform to host general-purpose applications;
  \item experimental evaluation of the compute platform with SPEC CPU 2017~\cite{10.1145/3185768.3185771} benchmarks and AFM image processing applications;
  \item analysis of the CO2 break-even points for the usage of the PS4 compute platform.
\end{itemize}

In Section~\ref{sec:opu}, we shortly summarize the upcycling of the optical unit of the PS4. We explain the process of executing general-purpose software on the compute platform of a PS4 in Section~\ref{sec:compute-hack}. In Section~\ref{sec:compute-performance}, we present our experimental evaluations and analyze the CO2 break-even points. We draw the envisioned goal of the entire PS4 upcycling initiative in Section~\ref{sec:dissemination} and conclude the paper in Section~\ref{sec:conclusion}.

\section{Related Work}
Generally, there is no wide body of research in the context of upcycling gaming consoles in the literature. However, there is related work on upcycling of computer systems in general. Yi~et~al.~\cite{yi2019upcycling} conduct a study on upcycling technologies, where they include computers. These technologies mostly focus on the upcycling of single components, such as capacitors, wire isolation or plastic. With that, they report a recycling ratio of $77.43\%$ for computers. Norbisrath~et~al.~\cite{norbisrath2025empowering} study upcycling from another level, which does not only focus on single components. They propose the use of old smartphones as IoT devices and edge gateways. To achieve this, they propose the installation of a general purpose Linux on the devices.
Orthogonal to specific upcycling technologies, there also exists related work of framing upcycling methodologies as teaching material for curricular activities. Weibert~et~al.~\cite{weibert2017creating} conduct a cross-national study of bottom up upcycling in computer clubs, where the major target is creating awareness for upcycling methodologies. However, the methodologies in this work are not centered around upcycling of computers or gaming consoles.

\section{Optical Pickup Unit: Nanoscale Imaging}
\label{sec:opu}
The core methodology of repurposing optical drives for nanoscale imaging is published in our previous work and is shortly summarized in the following.
The Optical Pickup Unit (OPU)~\cite{Hwu2018} from a PS4 can be upcycled into an AFM core optics by repurposing its astigmatic detection method to measure the displacement of the AFM cantilever. This process directly uses the OPU's laser diode, collimator lens, and objective lens to focus a coherent beam onto the cantilever, with the reflected light processed by a photodiode integrated circuit to detect sub-nanoscale cantilever deflections. The voice coil motor~\cite{Liao2025} is adapted to precisely align the laser on the cantilever and compensate for thermal drifts at nanoscale. This transformation utilizes all parts from the optical drive of PS4 with minimum parts such as scanner~\cite{Wang2013} and AFM framework integrated into a transformation kit.

\section{PS4 Compute Platform}
\label{sec:compute-hack}

In the scope of 100\% upcycling of a PlayStation 4, the actual computation components have to be considered. The PS4 is equipped with an AMD Liverpool CPU, which is a dedicated model for the PS4. The CPU is part of the Jaguar (16h) generation from 2013. The CPU contains 8 single-threaded cores, each clocked at 1.6GHz. Each core contains 32kB of L1 data and 32kB of L1 instruction cache. The cores are organized in two modules of four cores, each sharing a 2MB L2 cache. The platform is further equipped with an AMD GPU, clocked at 800MHz and 1843 GFLOPS. CPU and GPU share 8GB of GDDR5 RAM.

In order to make these computational facilities usable for the upcycled AFM application, the original operating system has to be replaced by a general-purpose OS. Since the platform has large technical similarities to regular desktop platforms from AMD, corresponding kernels, software, and drivers are available. There exists a wide community effort for porting and providing Linux kernels, drivers and distributions\footnote{\url{https://ps4linux.com/}}. In this work, we replace the original OS on the PS4 by a Linux distribution, which is taken from the mentioned community.

The process of booting Linux is shortly summarized as follows.
Since the PS4 does not support booting of other OSes by default, a workaround is used. There exist certain memory vulnerabilities in the integrated web browser of the default OS on the PS4. These allow the loading of third-party software into the memory of the PS4 console. As part of third-party software, a Linux kernel image is loaded into a ramdisk and executed. This starts the execution of a kernel, including a rescue shell. From this rescue shell, storage devices are mounted into the system and a root file system is set up. Subsequently, this allows us to start a regular Linux distribution, including desktop and window manager. The Linux kernel includes drivers for USB, Ethernet, and HDMI, allowing the usage of the PS4 similar to a regular desktop computer running Linux. The CPU realizes the x86 ISA, which allows the execution of a wide body of applications, additionally. We note that the shared RAM has to be statically separated for the CPU and GPU when booting the Linux kernel. In addition, the space for the kernel ramdisk has to be allocated. This leaves an available capacity of 5GB of RAM to the CPU.

\section{Computational Performance}
\label{sec:compute-performance}

In this section, we evaluate the computational capabilities of the upcycled PS4 and compare it to the straightforward alternative of using a new computer system for the data processing in the upcycled AFM. In addition to computational capabilities, we focus on the overall energy consumption and model a break-even point in terms of CO2 emission. This indicates to what extent the usage of the PS4 as a computing platform is worth in terms of CO2 emission.

In order to assess the computational facilities, we chose three different types of benchmark applications.
\begin{enumerate}%
    \item Two integer benchmarks from the SPEC CPU 2017 benchmark suite (SPECspeed\footnote{The SPECspeed suite focuses on latency instead of throughput.})~\cite{10.1145/3185768.3185771}, namely \texttt{605.mcf\_s} (route planning) and \texttt{641.leela\_s} (Monte Carlo tree search). They serve as a basis for general computing workload. The choice of the benchmarks was made by considering their feasibility to be executed on the limited RAM of the PS4.

    \item Two floating point benchmarks, \texttt{619.lbm\_s} (simulation of fluid dynamics) and \texttt{644.nab\_s} (simulation of molecular dynamics) from the SPEC CPU 2017 benchmark suite (SPECspeed)~\cite{10.1145/3185768.3185771}. Similarly, they represent a basis for general computing workload and were chosen by considering their feasibility on the upcycled PS4.

    \item A skin analysis tool for AFM images \cite{Wang2024} to evaluate an image analysis pipeline of the upcycled PS4, which applies YOLOv10 object detection models \cite{wang2024yolov10} to identify circular nano-size objects (CNOs) in corneocyte nanotexture images. These serve as biomarkers for evaluating skin barrier impairment in atopic dermatitis (AD). We execute five different model configurations, nano (\textbf{n}), small (\textbf{s}), medium (\textbf{m}), balanced (\textbf{b}), and extra large (\textbf{x}), on $512 \times 512$ pixel AFM images.
\end{enumerate}
Each of the SPEC benchmark applications is executed in two variants, namely \emph{base} and \emph{peak}. The base variant is compiled with consistent basic settings, while the peak variant uses individual optimization for the benchmark during compilation.

\subsection{Experimental Setup}

Each of the benchmark applications was executed on the PS4 with Linux Kernel 5.4.210. For comparison to the alternative of using a newly bought computer for the computation jobs, we executed each benchmark in addition on a Dell OptiPlex Micro 7010 PC running with Linux Kernel 6.1.0. The PC is equipped with an Intel Core i5-13500T CPU, which was released early 2023. The PC has a total of 8GB of RAM. We connect both devices, the PS4 and the PC, each to a power meter directly with the grid power supply. This allows us to measure the total power consumption of both systems. The power meter setup is clock synchronized with the PS4 and PC, such that we can precisely record the power consumption over a precise time duration of execution in each of the systems. For the SPEC benchmarks, we utilize pre and post benchmark monitors to track the exact time of each benchmark execution. For the AFM image processing, we track the execution time manually.

\subsection{Experimental Results}

\begin{figure}

  \begin{tikzpicture}[overlay]
    \node[] () at (-1.8,0) {PC};
    \draw[dashed, line width=1, black!40!white] (-4,-0.2) -- (-0.1,-0.2) -- (-0.1,-11.6) -- (-4,-11.6) -- (-4,-0.2);

    \node[] () at (1.8,0) {PS4};
    \draw[dashed, line width=1, black!40!white] (4,-0.2) -- (0.1,-0.2) -- (0.1,-11.6) -- (4,-11.6) -- (4,-0.2);
  \end{tikzpicture}

\subfloat[\colorbox{white}{605.mcf (base)}]{
  \begin{minipage}{.25\textwidth}
    \includegraphics[width=\textwidth]{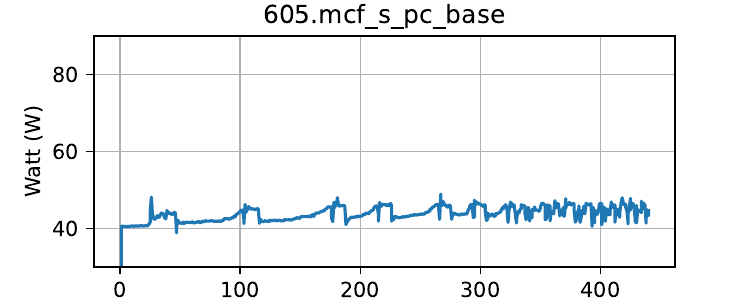}
    \centering
    \scriptsize Time (s)
  \end{minipage}\hspace*{-.5cm}
  \begin{minipage}{.25\textwidth}
    \includegraphics[width=\textwidth]{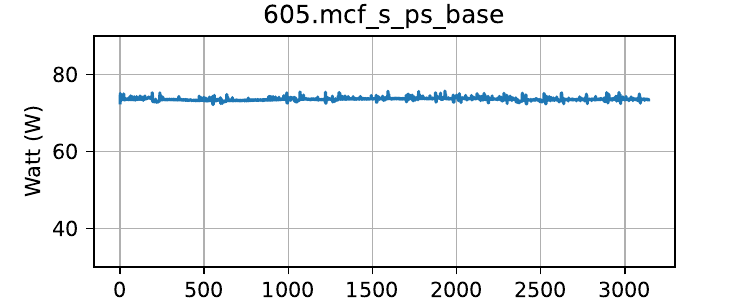}
    \centering
    \scriptsize Time (s)
  \end{minipage}
}

\subfloat[\colorbox{white}{605.mcf (peak)}]{
  \begin{minipage}{.25\textwidth}
    \includegraphics[width=\textwidth]{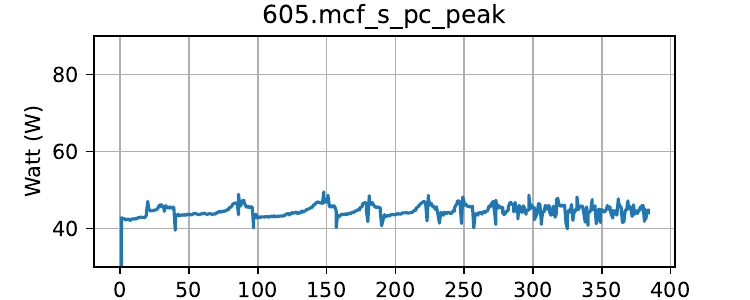}
    \centering
    \scriptsize Time(s)
  \end{minipage}\hspace*{-.5cm}
  \begin{minipage}{.25\textwidth}
    \includegraphics[width=\textwidth]{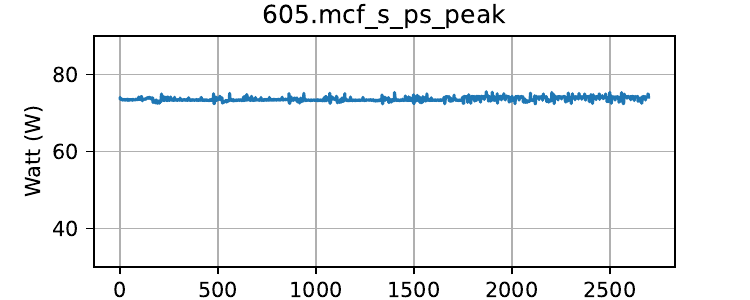}
    \centering
    \scriptsize Time (s)
  \end{minipage}
}

\subfloat[\colorbox{white}{641.leela (base)}]{
  \begin{minipage}{.25\textwidth}
    \includegraphics[width=\textwidth]{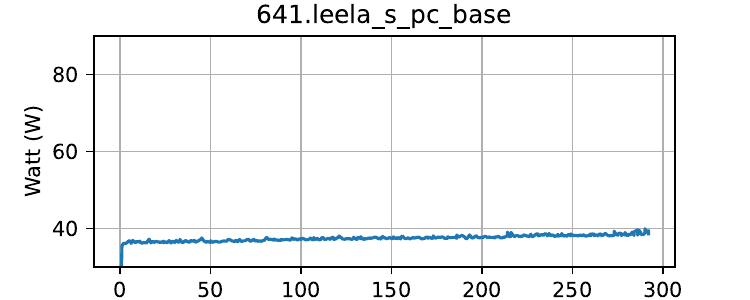}
    \centering
    \scriptsize Time (s)
  \end{minipage}\hspace*{-.5cm}
  \begin{minipage}{.25\textwidth}
    \includegraphics[width=\textwidth]{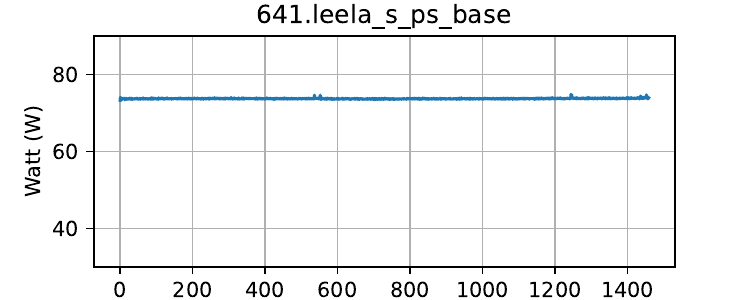}
    \centering
    \scriptsize Time (s)
  \end{minipage}
}

\subfloat[\colorbox{white}{641.leela (peak)}]{
  \begin{minipage}{.25\textwidth}
    \includegraphics[width=\textwidth]{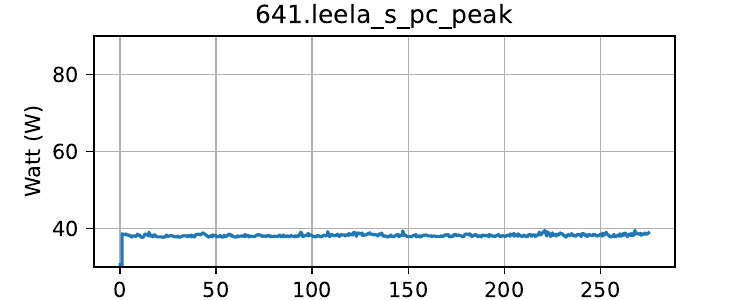}
    \centering
    \scriptsize Time (s)
  \end{minipage}\hspace*{-.5cm}
  \begin{minipage}{.25\textwidth}
    \includegraphics[width=\textwidth]{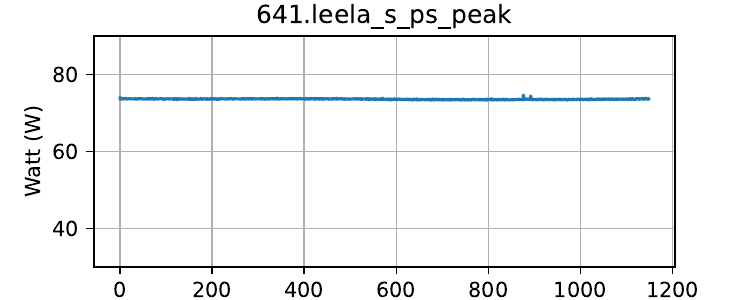}
    \centering
    \scriptsize Time (s)
  \end{minipage}
}
  \caption{SPEC CPU 2017 Integer Benchmarks Power Consumption. (Left: PC, Right: PS4)}
  \label{fig:specint}
\end{figure}

\begin{figure}

  \begin{tikzpicture}[overlay]
    \node[] () at (-1.8,0) {PC};
    \draw[dashed, line width=1, black!40!white] (-4,-0.2) -- (-0.1,-0.2) -- (-0.1,-11.6) -- (-4,-11.6) -- (-4,-0.2);

    \node[] () at (1.8,0) {PS4};
    \draw[dashed, line width=1, black!40!white] (4,-0.2) -- (0.1,-0.2) -- (0.1,-11.6) -- (4,-11.6) -- (4,-0.2);
  \end{tikzpicture}

\subfloat[\colorbox{white}{619.lbm (base)}]{
  \begin{minipage}{.25\textwidth}
    \includegraphics[width=\textwidth]{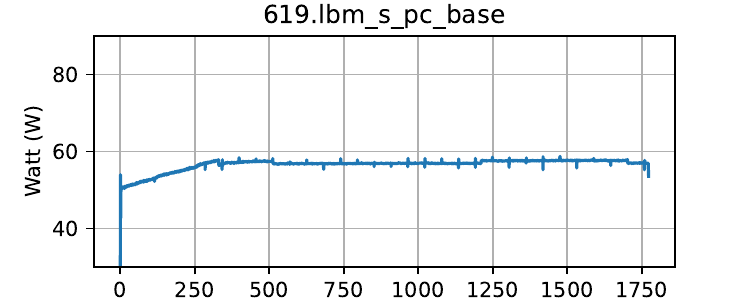}
    \centering
    \scriptsize Time (s)
  \end{minipage}\hspace*{-.5cm}
  \begin{minipage}{.25\textwidth}
    \includegraphics[width=\textwidth]{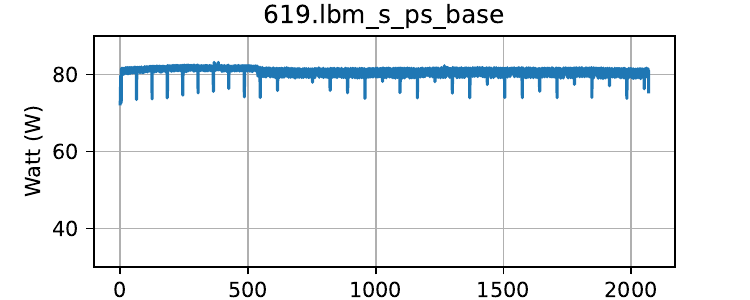}
    \centering
    \scriptsize Time (s)
  \end{minipage}
}

\subfloat[\colorbox{white}{619.lbm (peak)}]{
  \begin{minipage}{.25\textwidth}
    \includegraphics[width=\textwidth]{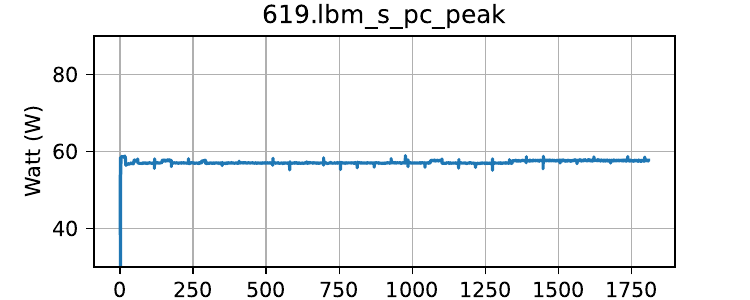}
    \centering
    \scriptsize Time (s)
  \end{minipage}\hspace*{-.5cm}
  \begin{minipage}{.25\textwidth}
    \includegraphics[width=\textwidth]{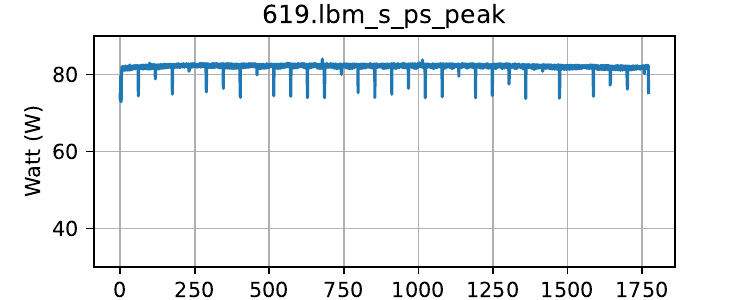}
    \centering
    \scriptsize Time (s)
  \end{minipage}
}

\subfloat[\colorbox{white}{644.nab (base)}]{
  \begin{minipage}{.25\textwidth}
    \includegraphics[width=\textwidth]{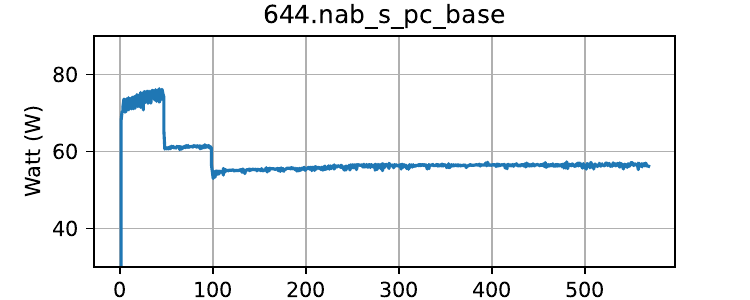}
    \centering
    \scriptsize Time (s)
  \end{minipage}\hspace*{-.5cm}
  \begin{minipage}{.25\textwidth}
    \includegraphics[width=\textwidth]{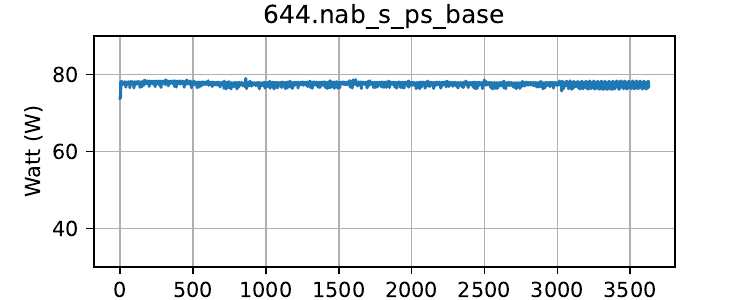}
    \centering
    \scriptsize Time (s)
  \end{minipage}
}

\subfloat[\colorbox{white}{644.nab (peak)}]{
  \begin{minipage}{.25\textwidth}
    \includegraphics[width=\textwidth]{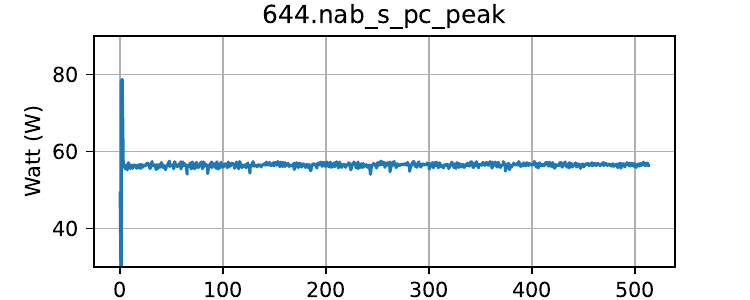}
    \centering
    \scriptsize Time (s)
  \end{minipage}\hspace*{-.5cm}
  \begin{minipage}{.25\textwidth}
    \includegraphics[width=\textwidth]{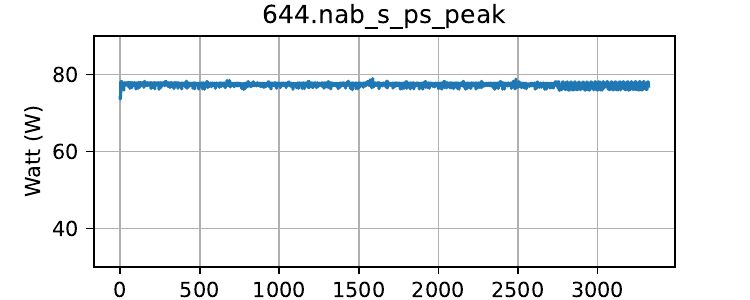}
    \centering
    \scriptsize Time (s)
  \end{minipage}
}

  \caption{SPEC CPU 2017 Floating-Point Benchmarks Power Consumption. (Left: PC, Right: PS4)}
  \label{fig:specfloat}
\end{figure}

\begin{figure}

  \begin{tikzpicture}[overlay]
    \node[] () at (-1.8,0) {PC};
    \draw[dashed, line width=1, black!40!white] (-4,-0.2) -- (-0.1,-0.2) -- (-0.1,-14.6) -- (-4,-14.6) -- (-4,-0.2);

    \node[] () at (1.8,0) {PS4};
    \draw[dashed, line width=1, black!40!white] (4,-0.2) -- (0.1,-0.2) -- (0.1,-14.6) -- (4,-14.6) -- (4,-0.2);
  \end{tikzpicture}

\subfloat[Configuration: nano]{
  \begin{minipage}{.25\textwidth}
    \includegraphics[width=\textwidth]{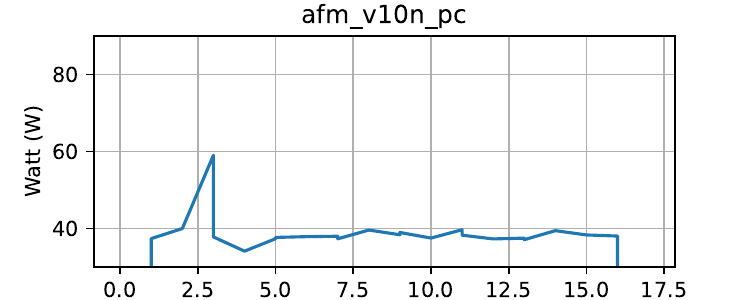}
    \centering
    \scriptsize Time (s)
  \end{minipage}\hspace*{-.5cm}
  \begin{minipage}{.25\textwidth}
    \includegraphics[width=\textwidth]{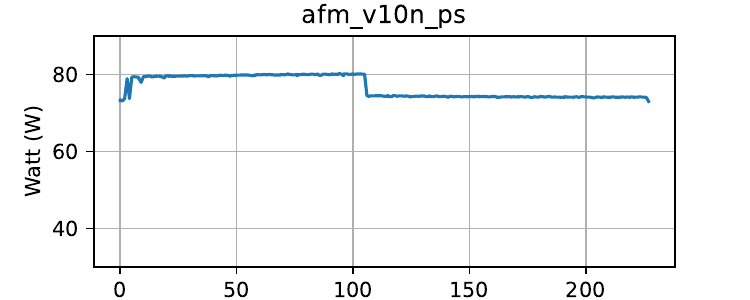}
    \centering
    \scriptsize Time (s)
  \end{minipage}
}

\subfloat[Configuration: small]{
  \begin{minipage}{.25\textwidth}
    \includegraphics[width=\textwidth]{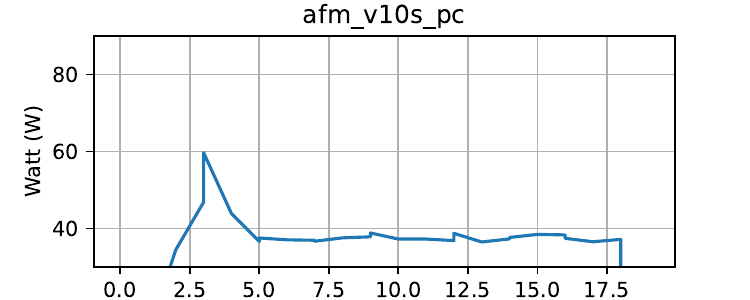}
    \centering
    \scriptsize Time (s)
  \end{minipage}\hspace*{-.5cm}
  \begin{minipage}{.25\textwidth}
    \includegraphics[width=\textwidth]{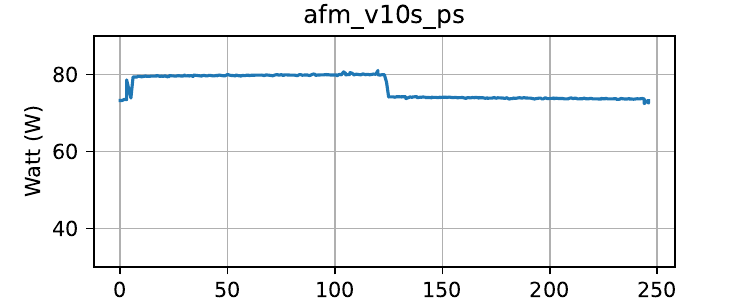}
    \centering
    \scriptsize Time (s)
  \end{minipage}
}

\subfloat[Configuration: medium]{
  \begin{minipage}{.25\textwidth}
    \includegraphics[width=\textwidth]{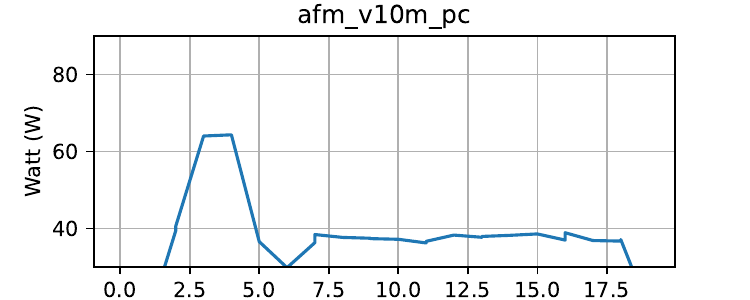}
    \centering
    \scriptsize Time (s)
  \end{minipage}\hspace*{-.5cm}
  \begin{minipage}{.25\textwidth}
    \includegraphics[width=\textwidth]{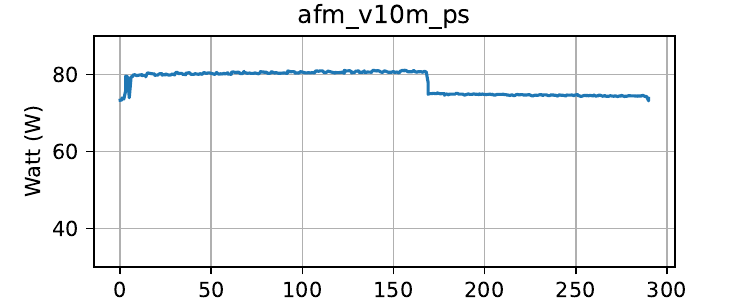}
    \centering
    \scriptsize Time (s)
  \end{minipage}
}

\subfloat[Configuration: balanced]{
  \begin{minipage}{.25\textwidth}
    \includegraphics[width=\textwidth]{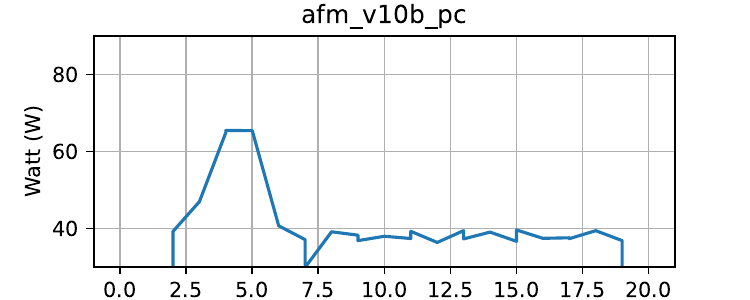}
    \centering
    \scriptsize Time (s)
  \end{minipage}\hspace*{-.5cm}
  \begin{minipage}{.25\textwidth}
    \includegraphics[width=\textwidth]{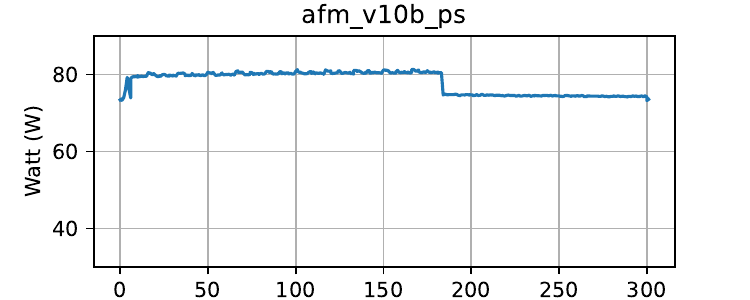}
    \centering
    \scriptsize Time (s)
  \end{minipage}
}

\subfloat[Configuration: extra large]{  \begin{minipage}{.25\textwidth}
    \includegraphics[width=\textwidth]{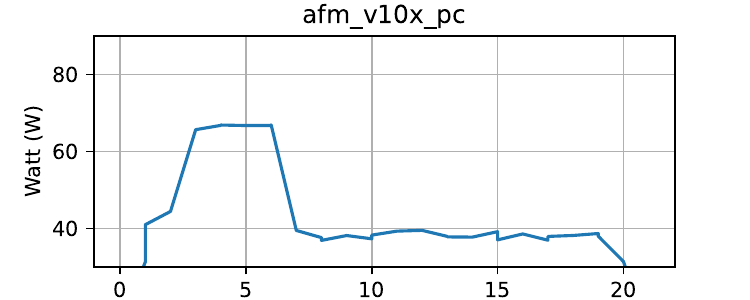}
    \centering
    \scriptsize Time (s)
  \end{minipage}\hspace*{-.5cm}
  \begin{minipage}{.25\textwidth}
    \includegraphics[width=\textwidth]{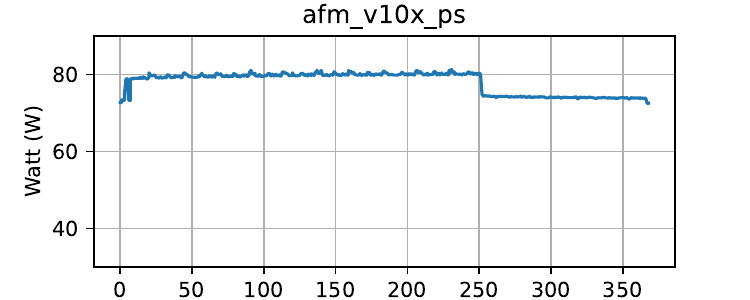}
    \centering
    \scriptsize Time (s)
  \end{minipage}
}

\vspace{1ex}
  \caption{AFM Image Processing Benchmarks Power Consumption. (Left: PC, Right: PS4)}
  \label{fig:afmimage}
\end{figure}

\Cref{fig:specint,fig:specfloat,fig:afmimage} depict the dynamic power traces of the PC (left plots) and the PS4 (right plots) for the different applications (top to bottom) within each type of benchmark, namely SPEC integer, SPEC floating-point and AFM image processing, respectively. The x-axis depicts elapsed time in seconds, the y-axis power consumption in watts.
\begin{table}
\scalebox{0.95}{
  \begin{tabular}{p{3.5cm}|p{.8cm}p{1cm}|p{1cm}p{1.2cm}}
    \textbf{Benchmark}&\textbf{Time (s)}&\textbf{Energy (kWh)}&\textbf{Normal. Time}&\textbf{Normal. Energy}\\
    \hline
    605.mcf\_s\_\textbf{pc}\_base&440&0.00535&&\\
    605.mcf\_s\_\textbf{ps4}\_base&3142&0.06421&7.14&12.00\\
    605.mcf\_s\_\textbf{pc}\_peak&384&0.00475&&\\
    605.mcf\_s\_\textbf{ps4}\_peak&2698&0.05514&7.03&11.61\\
    \hline
    641.leela\_s\_\textbf{pc}\_base&292&0.00304&&\\
    641.leela\_s\_\textbf{ps4}\_base&1458&0.02986&4.99&9.82\\
    641.leela\_s\_\textbf{pc}\_peak&275&0.00291&&\\
    641.leela\_s\_\textbf{ps4}\_peak&1148&0.02347&4.17&8.07\\
    \hline
    619.lbm\_s\_\textbf{pc}\_base&1773&0.02787&&\\
    619.lbm\_s\_\textbf{ps4}\_base&2068&0.04643&1.17&1.67\\
    619.lbm\_s\_\textbf{pc}\_peak&1808&0.02873&&\\
    619.lbm\_s\_\textbf{ps4}\_peak&1772&0.04039&0.98&1.41\\
    \hline
    644.nab\_s\_\textbf{pc}\_base&568&0.00913&&\\
    644.nab\_s\_\textbf{ps4}\_base&3626&0.07820&6.38&8.57\\
    644.nab\_s\_\textbf{pc}\_peak&513&0.00805&&\\
    644.nab\_s\_\textbf{ps4}\_peak&3321&0.07140&6.47&8.87\\
    \hline
    afm\_v10n\_\textbf{pc} (nano)&17&0.00017&&\\
    afm\_v10n\_\textbf{ps4} (nano) &227&0.00484&13.35&28.47\\
    afm\_v10s\_\textbf{pc} (small)&19&0.00018&&\\
    afm\_v10s\_\textbf{ps4} (small)&246&0.00524&12.95&29.11\\
    afm\_v10m\_\textbf{pc} (medium)&19&0.00020&&\\
    afm\_v10m\_\textbf{ps4} (medium) &290&0.00627&15.26&31.35\\
    afm\_v10b\_\textbf{pc} (balanced)&20&0.00020&&\\
    afm\_v10b\_\textbf{ps4} (balanced) &301&0.00651&15.05&32.55\\
    afm\_v10x\_\textbf{pc}  (extra large)&21&0.00024&&\\
    afm\_v10x\_\textbf{ps4}  (extra large)&368&0.00797&17.52&33.21\\

  \end{tabular}}

  \vspace{1ex}
  \caption{Energy Consumption and Latency Comparison.}
  \label{tab:energy}
\end{table}
\Cref{tab:energy} shows the total elapsed time for each benchmark together with the total energy consumption. For the results of the PS4, we furthermore provide the relative factor of execution time and energy consumption increase, compared to the same benchmark on the PC.

The dynamic power traces in \Cref{fig:specint,fig:specfloat,fig:afmimage} show that the \emph{PS4 is almost constantly running on high power consumption}, whilst the PC executes in different phases. Especially for the AFM image processing applications, the power consumption of the PC is significantly higher in the starting phase. This suggests that voltage scaling and idling is probably not properly implemented in the Linux kernel for the PS4.

For the floating-point benchmarks (\Cref{fig:specfloat}), generally, higher power consumption of the PC and PS4 can be observed. Especially in the case of the PC, the power consumption for the floating-point benchmarks is higher than the power consumption of the integer benchmarks and large parts of the AFM image analysis. The relative difference between the PC and PS4, however, is notably smaller in terms of power consumption. This suggests that the PC is less advantageous in floating-point computations compared to the PS4.

\Cref{tab:energy} summarizes the execution time and energy consumption of the evaluated applications. We normalize the execution time (energy consumption, respectively) of a configuration on the upcycled PS4 to that on the PC, denoted as \emph{normalized time} (\emph{normalized energy}, respectively). The increased execution time on the upcycled PS4 is the main driver for the increased energy consumption in most cases (except 619.lbm peak). Furthermore, as PS4 consumes more power in general, this further contributes an additional factor of $\approx 2\times$ in the energy consumption for the SPEC integer benchmarks and the AFM image processing.
The AFM image processing applications have a significantly higher increase in runtime than the SPEC benchmark applications. We note that the execution of the Yolo model in PyTorch uses optimization on the PC, e.g., vector processing, which is not available on the PS4. These findings suggest that a specialized implementation of the AFM image processing for the PS4 should be approached to improve the efficiency of upcycling.

\subsection{CO2 Break-Even Point}
From the previous benchmarks and results, the downside of using the PS4 instead of a new PC, namely the increased energy consumption, can be well quantified. Next, we focus on the downside of using a new PC instead of the PS4, namely the CO2 emission for producing a new computer. We determine the break-even point, to which degree it is beneficial to use the PS4 for computation tasks in terms of CO2 emissions.
For the PC used in this paper, namely the Dell OptiPlex Micro 7010, the manufacturer reports a breakdown of the CO2 emission of the device\footnote{\url{https://www.delltechnologies.com/asset/de-de/products/desktops-and-all-in-ones/technical-support/dell-optiplex-micro-7010-pcf-datasheet.pdf}}. According to this, the mean total CO2 emission ranges from $\approx 200$ to $\approx 300$ kg CO2. The manufacturing takes $\approx 75\%$ of the amount, namely $150$ to $225$ kg CO2. For the PS4, no emissions are accounted for manufacturing, since this paper positions upcycling of used PS4 consoles, which are available and would be trashed otherwise. For the sake of simplicity, we account for no further CO2 emissions for PS4 consoles.

Using PS4 for computation tasks is worth in terms of CO2, as long as the total CO2 emission caused by the increased energy consumption does not exceed $150-225$ kg of CO2. The average CO2 emission per kWh of electric power is reported to be $\approx 0.37$ kg in the US\footnote{\url{https://www.eia.gov/tools/faqs/faq.php?id=74&t=11}} and $\approx 0.2$ kg in Europe\footnote{\url{https://www.eea.europa.eu/en/analysis/indicators/greenhouse-gas-emission-intensity-of-1}}. Thus, the break-even point for additional energy consumption is determined to be between a budget of $405$ and $1125$ kWh.

\begin{table}
\scalebox{0.95}{
  \begin{tabular}{p{2.8cm}|p{1.78cm}|p{1.58cm}p{1.58cm}}
    &\textbf{Executions}&\textbf{Relative Runtime PC (h)}&\textbf{Relative Runtime PS4 (h)}\\
    \hline
    605.mcf\_s\_base&6880-19113&840-2336&6004-16681\\
    605.mcf\_s\_peak&8037-22325&857-2381&6023-16731\\
    \hline
    641.leela\_s\_base&15100-41946&1224-3402&6115-16988\\
    641.leela\_s\_peak&19698-54717&1504-4179&6281-17448\\
    \hline
    619.lbm\_s\_base&21821-60614&10746-29852&12534-34819\\
    619.lbm\_s\_peak&34734-96483&17444-48455&17096-47491\\
    \hline
    644.nab\_s\_base&5863-16287&925-2569&5905-16404\\
    644.nab\_s\_peak&6393-17758&911-2530&5897-16381\\
    \hline
    afm\_v10n (nano)&86723-240899&409-1137&5468-15190\\
    afm\_v10s (small)&80039-222332&422-1173&5469-15192\\
    afm\_v10m (medium)&66721-185337&352-978&5374-14929\\
    afm\_v10b (balanced)&64183-178288&356-990&5366-14906\\
    afm\_v10x (extra large)&52393-145536&305-848&5355-14877\\

  \end{tabular}}
  \vspace{1ex}
  \caption{CO2 Break-Even Point with $405-1125$ kWh Budget}
  \label{tab:co2}
\end{table}

The energy budget for the break-even point allows deriving the amount of executions of each benchmark, that can be executed before reaching the budget. Based on this number, the relative runtime can be computed on the PC and on the PS4. The respective results are reported in \Cref{tab:co2}.
Considering the AFM image analysis, the break-even point in additional energy consumption is equivalent to $86723-240899$ executions of the YoloV10n model or $52393-145536$ executions of the YoloV10x model. This corresponds to a runtime of $409-1137$ hours on the PC and $5468-15190$ hours on the PS4 for the YoloV10n model and $305-848$ hours on the PC and $5355-14877$ hours on the PS4 for the YoloV10x model. These results highlight that using the PS4 for computation tasks is worth using a newly bought PC in terms of CO2, as long as the total number of image analysis jobs being run during the device lifetime does not exceed at least several ten thousands. It has to be noted, that this consideration does not model idle times between the actual execution. However, even considering permanent execution without intermediate idle time, several thousand hours of relative execution time on the PS4 can be possible before reaching the break-even point.

As reported earlier, the AFM image analysis performs significantly worse in terms of additional energy consumption on the PS4, compared to the SPEC benchmarks. This is partially caused by lacking usage of hardware acceleration.
Considering the other extreme, where the PS4 performs relatively good in terms of additional energy consumption, the execution of the 641.leela base benchmark is considered. The break-even point is determined as $15100-41946$ runs of the benchmark, which corresponds to $1224-3402$ hours execution time on the PC and $6115-16988$ hours execution time on the PS4. While the relative execution time on the PS4 is in a similar scale as for the AFM image analysis, the relative execution time on the PC is significantly longer. This aligns well with the observed lower execution time overhead in \Cref{tab:energy}.

\section{Dissemination of the Upcycling Methodology}
\label{sec:dissemination}

After investigating the feasibility of executing compute workloads on an upcycled PS4 in the scope of an AFM in the previous sections, we draw an overall vision of the dissemination of these results on a larger scope in this section. The previously published technical details on the remodeling of the optical unit, together with the feasibility study of the compute platform in this paper, contain sufficient information to expect the technical feasibility of a 100\% upcycled PS4 to an AFM. As mentioned earlier, the 100\% upcycling is not meant to serve as a product itself, but the methodology of upcycling is promoted as the major target. This methodology is envisioned to be disseminated into schools and educational activities, such that wide awareness of upcycling can be provided on a concrete device.
The dissemination of the PS4 upcycling methodology promotes a practical approach to transforming consoles into AFMs using transformation kits. These kits will integrate modular hardware to repurpose optical components and Linux-based software to leverage its CPU for precise control and image processing. Featuring open-source digital guidelines, the kits empower students to assemble AFMs through accessible educational resources. Open-source protocols and online training modules will drive adoption in schools and makerspaces to support a circular economy.

\section{Conclusion}
\label{sec:conclusion}
This paper is positioned as a feasibility study for a large future initiative of 100\% upcycling of gaming consoles into AFMs. While the technical feasibility of the transformation of the optical pickup unit to a nanoscale imaging element is already shown in the literature, the compute power of the gaming consoles has not been explored. We focus on the feasibility of the compute platform of the PS4 in this paper. We show how to run a general-purpose operating system on the PS4 in order to host a wide body of software applications, including AFM-specific image processing. In addition, we experimentally evaluated the computational power of the upcycled PS4 and demonstrated the corresponding break-even points in terms of CO2 emission. The results show that the PS4 is a feasible choice for hosting the required compute platform for the AFM when the total compute time during the expected remaining lifetime does not exceed at least several thousand hours. Furthermore, the results suggest implementing a tailored version of the AFM image analysis to fully exploit the strength of the PS4 compute platform.

\bibliographystyle{abbrv}
\bibliography{references}

\end{document}